\documentclass[%
 print,
 amsmath,amssymb,
 aps,
 pra,
 superscriptaddress,
]{revtex4-2}

\usepackage{graphicx}
\usepackage{dcolumn}
\usepackage{bm}
\usepackage{physics} 
\usepackage{hyperref} 
\hypersetup{
    colorlinks=true,      
    linkcolor=blue,       
    citecolor=red,        
    urlcolor=cyan,        
    pdfborder={0 0 0},    
}
\usepackage{enumerate}
\usepackage{orcidlink} 

\begin{document}

\preprint{APS/123-QED}
 
\title{Transmitted-Local-Oscillator-Assisted Quantum Receiver for Binary Coherent States under Phase Diffusion}

\author{Enhao Bai\,\orcidlink{0009-0009-5537-5858}}
  \affiliation{Information Support Force Engineering University, Wuhan 430035, China}
  \affiliation{School of Computer, Electronics and Information, Guangxi University, Nanning 530006, China}
\author{Fengkai Sun\,\orcidlink{0009-0007-6161-7652}}
  \affiliation{School of Computer, Electronics and Information, Guangxi University, Nanning 530006, China}

\author{Hao Yang\,\orcidlink{0009-0000-2646-6341}}
  \affiliation{School of Information and Communication, National University of Defense Technology, Wuhan 430035, China}
  \affiliation{Information Support Force Engineering University, Wuhan 430035, China}
\author{Zhuoxuan Ma\,\orcidlink{0009-0000-8263-1313}}
  \affiliation{Information Support Force Engineering University, Wuhan 430035, China}

\author{Tianyi Wu}
  \affiliation{Information Support Force Engineering University, Wuhan 430035, China}
\author{Rui Chang\,\orcidlink{0009-0008-4129-9244}}
  \affiliation{Information Support Force Engineering University, Wuhan 430035, China}
\author{Yang Ran}
  \affiliation{Information Support Force Engineering University, Wuhan 430035, China}
  \affiliation{School of Information and Communication, National University of Defense Technology, Wuhan 430035, China}
\author{Zichao Zhou}
  \affiliation{Information Support Force Engineering University, Wuhan 430035, China}
  \affiliation{School of Information and Communication, National University of Defense Technology, Wuhan 430035, China}
\author{Huankai Zhang}
  \affiliation{Information Support Force Engineering University, Wuhan 430035, China}
  \affiliation{School of Information and Communication, National University of Defense Technology, Wuhan 430035, China}
\author{Jian Peng\,\orcidlink{0000-0002-1370-4184}}%
  \email{pengjian@nudt.edu.cn}
  \affiliation{Information Support Force Engineering University, Wuhan 430035, China}
  \affiliation{School of Information and Communication, National University of Defense Technology, Wuhan 430035, China}

\author{Chen Dong}
  \email{dongchengfkd@163.com}
  \affiliation{Information Support Force Engineering University, Wuhan 430035, China}
  \affiliation{School of Information and Communication, National University of Defense Technology, Wuhan 430035, China}

\author{Zhenrong Zhang\,\orcidlink{0000-0003-1125-6637}}
  \email{zzr76@gxu.edu.cn}
  \affiliation{School of Computer, Electronics and Information, Guangxi University, Nanning 530006, China}

\date{\today}

\begin{abstract}
Phase diffusion significantly degrades the discrimination performance of displacement-based quantum receivers by compromising the phase coherence between the received signal and the local oscillator. In this work, we investigate binary phase-shift keying (BPSK) coherent-state discrimination assisted by a transmitted local oscillator (TLO) under common Gaussian phase diffusion and a fixed total transmitted photon-number constraint. We propose a two-stage quantum-enhanced receiver that combines adaptive displacement and photon-number-resolving detection for preliminary symbol discrimination with TLO-assisted conditional nulling and photon-number-resolving detection for final decision-making, without explicit carrier-phase estimation. Under perfect interference, we derive the average error probability and analytically establish the optimal energy-matching condition between the retained signal and TLO. Numerical results show that the proposed receiver can outperform both conventional adaptive displacement receivers and homodyne detection under identical phase-diffusion conditions, particularly in the strong-phase-diffusion regime. Once the optimal first-stage energy reaches a plateau, the optimized error probability decreases exponentially with the total transmitted mean photon number. We further show that photon-number-resolving detection combined with threshold optimization mitigates performance degradation induced by imperfect interference while ensuring that the final error probability does not exceed the preliminary error probability. These results demonstrate the potential of combining adaptive non-Gaussian measurements with a co-propagating optical phase reference for robust coherent-state discrimination.

\end{abstract}

\maketitle

\section{Introduction}
Binary phase-shift keying (BPSK), which encodes binary information into two coherent states $\ket{\pm\alpha}$ with opposite phases, is a fundamental modulation format in optical communication. Classical BPSK receivers typically employ homodyne detection to discriminate the two states by measuring the appropriate field quadrature. The resulting error probability defines the conventional standard quantum limit (SQL)\cite{review_2021}. However, homodyne detection is not the optimal quantum measurement for discriminating nonorthogonal coherent states. The Helstrom bound establishes the minimum average error probability achievable by any physically allowed quantum measurement, revealing a substantial performance gap between conventional homodyne detection and optimal quantum measurements, particularly in the weak-signal regime \cite{Helstrom,Helstrom_02,Helstrom_03}. This gap has motivated the development of various quantum-enhanced receivers, including the Kennedy receiver\cite{Kennedy}, Dolinar receiver\cite{Dolinar}, optimized displacement receivers\cite{ODR_01,ODR_02}, and adaptive displacement receivers \cite{Partition_MAP_ODR}. By combining coherent displacement with single-photon or photon-number-resolving detection, these receivers exploit non-Gaussian measurements to achieve discrimination performance beyond the homodyne SQL.

Despite these advances, the performance of displacement-based quantum receivers critically depends on the phase coherence between the received signal and the local oscillator (LO). In practical optical communication systems, finite laser linewidth, frequency fluctuations, and propagation-induced disturbances introduce random phase deviations that cannot always be accurately tracked or compensated. Under phase diffusion, the BPSK coherent states $\ket{\pm\alpha}$ undergo a random phase rotation to $\ket{\pm\alpha e^{i\phi}}$, where $\phi$ denotes the stochastic phase offset relative to the receiver's local reference \cite{Phase_Diffusion_01, Phase_Diffusion_02}. Such phase uncertainty compromises the interference between the signal and the displacement field, resulting in imperfect nulling and reduced distinguishability of the photon-counting statistics \cite{Phase_Diffusion_03}. Consequently, displacement-based receivers designed for phase-matched conditions may suffer substantial performance degradation in the presence of phase diffusion \cite{Olivares_2024,Enhao_Bai_ISKennedy}. Preserving the discrimination advantage of quantum-enhanced receivers under phase uncertainty therefore remains an important challenge.

One approach is to transmit an optical phase reference alongside the information-bearing signal, commonly referred to as a transmitted local oscillator (TLO). When generated from the same optical source and subjected to common phase fluctuations during propagation, the signal and TLO preserve their relative phase despite the uncertainty in their absolute optical phase. This principle has been exploited in self-homodyne detection, pilot-assisted coherent communication, and continuous-variable quantum communication \cite{TLO_BPSK_2002,Qi_Bing_2015,SHD_xi,SHD_review_xi,Tang_ming_2025}. Conventional TLO-assisted reception predominantly relies on quadrature measurements, leaving the potential discrimination advantage of non-Gaussian measurements relatively unexplored in this setting. Moreover, under a fixed total transmitted photon-number constraint, allocating photons to the TLO necessarily reduces the energy available for information encoding. This introduces a fundamental trade-off between establishing a reliable phase reference and maintaining signal distinguishability. These considerations motivate the integration of a co-propagating optical reference into a quantum-enhanced receiver, together with the optimization of its transmitted energy allocation.

In this work, we investigate the minimum-error discrimination of TLO-assisted BPSK (TLO-BPSK) coherent states under common Gaussian phase diffusion and propose a two-stage quantum-enhanced receiver. In Stage A, a fraction of the received signal undergoes sequential adaptive displacement using an independently generated LO, followed by photon-number-resolving detection. The accumulated measurement outcomes are processed through Bayesian inference to obtain a preliminary symbol decision. In Stage B, the TLO is conditionally phase-rotated according to this decision and interferes with the remaining signal to achieve exact nulling of the preliminarily selected hypothesis. Owing to the preserved signal--TLO relative phase, the resulting photon-counting statistics are independent of the common random phase, enabling conditional correction of erroneous preliminary decisions without explicit carrier-phase estimation. We derive the overall error probability and analytically establish the optimal energy-matching condition between the retained signal and TLO, reducing the energy-allocation problem to a one-dimensional optimization. Numerical results demonstrate that the proposed receiver can outperform both conventional adaptive displacement receivers \cite{Partition_MAP_ODR} and the homodyne SQL \cite{Phase_Diffusion_03} under identical transmitted photon-number constraints, with particularly pronounced advantages in the presence of strong phase diffusion.
Beyond the ideal interference scenario, we investigate the influence of imperfect mode matching between the retained signal and TLO. Numerical results show that the proposed receiver still outperforms the conventional adaptive displacement receiver under certain conditions.

The remainder of this paper is organized as follows. Section~II introduces the TLO-BPSK signal model and analyzes its fundamental quantum discrimination limits under phase diffusion. Section~III presents the proposed two-stage quantum-enhanced receiver, derives its error probability, and establishes the optimal energy-allocation condition. Section IV presents and discusses the numerical results. Section~V examines the impact of imperfect interference. Finally, Section~VI concludes the paper.

\section{TLO-Assisted BPSK under Phase Diffusion}
We consider a binary phase-shift keying (BPSK) communication system with two equiprobable symbols $m\in\{0,1\}$, where $\pi_0=\pi_1=1/2$.
At the transmitter, an information-bearing coherent state $\ket{\pm\alpha}$ is generated together with a transmitted local oscillator (TLO) in the coherent state $\ket{\gamma}$.
The mean photon numbers of the signal and TLO are denoted by $N_{\rm s}=|\alpha|^2$ and $N_{\rm LO}=|\gamma|^2$, respectively. 
Without loss of generality, the coherent amplitudes $\alpha$ and $\gamma$ are taken to be real and nonnegative. To ensure a fair comparison under a finite optical energy budget, the total transmitted mean photon number is constrained to
\begin{equation}
    N_{\rm tot}=N_{\rm s}+N_{\rm LO}
    =\alpha^2+\gamma^2.
\end{equation}
The fraction of the total energy allocated to the TLO is defined as
\begin{equation}
    f_{\rm LO}=\frac{N_{\rm LO}}{N_{\rm tot}}
    =\frac{\gamma^2}{\alpha^2+\gamma^2}.
\end{equation}

In the absence of phase noise, the transmitted two-mode coherent state corresponding to symbol $m$ is given by
\begin{equation}
    \ket{\Psi_m}
    =\ket{s_m\alpha}_{\rm s}
    \otimes\ket{\gamma}_{\rm LO},
    \qquad s_m=(-1)^{m+1}.
\end{equation}
Here, the binary information is encoded exclusively in the signal mode, whereas the TLO serves as a co-propagating optical phase reference. Under the fixed-energy constraint, increasing the TLO energy necessarily reduces the energy available for information encoding, introducing a fundamental trade-off between reference strength and signal distinguishability.

In practical optical communication systems, laser phase noise, propagation-induced fluctuations, and phase mismatch between the transmitted field and the receiver's local reference give rise to random phase uncertainty. We model this effect using Gaussian phase diffusion, characterized by a stochastic phase $\phi$ with probability density
\begin{equation}
    p_{\Phi}(\phi)
    =\frac{1}{\sqrt{2\pi\sigma^2}}
    \exp\left(-\frac{\phi^2}{2\sigma^2}\right),
\end{equation}
whose standard deviation $\sigma>0$ denotes the strength of noise. Since the signal and TLO originate from the same optical source and are assumed to experience identical phase fluctuations during propagation, their phase noise is modeled as a common random rotation. For a given realization of $\phi$, the corresponding received two-mode state is
\begin{equation}
    \ket{\Psi_m(\phi)}
    =\ket{s_m\alpha e^{i\phi}}_{\rm s}
    \otimes\ket{\gamma e^{i\phi}}_{\rm LO}.
    \label{eq:input_phaseDiffuse_pure}
\end{equation}
Since the receiver has no direct knowledge of the instantaneous phase $\phi$, the relevant quantum states for minimum-error discrimination are obtained by averaging the conditional pure states over the phase distribution. The resulting mixed states are given by \cite{Phase_Diffusion_01}
\begin{equation}
    \rho_m^{\rm pd}
    =\int_{-\infty}^{+\infty}
    p_{\Phi}(\phi)
    \ket{\Psi_m(\phi)}
    \bra{\Psi_m(\phi)}
    {\rm d}\phi.
\end{equation}

Minimum-error discrimination of binary phase-encoded coherent states assisted by a finite-energy optical reference has previously been investigated under complete phase randomization \cite{TLO_BPSK_2002}. Here, we consider common Gaussian phase diffusion with a finite phase uncertainty and evaluate the Helstrom bound under a fixed total transmitted photon-number constraint \cite{Helstrom,Helstrom_02,Helstrom_03}.
\begin{equation}
    P_{\rm Hel}^{\rm TLO}
    =\frac{1}{2}\left(
    1-\frac{1}{2}
    \left\|\rho_0^{\rm pd}-\rho_1^{\rm pd}\right\|_1
    \right),
\end{equation}
where $\|A\|_1={\rm Tr}\sqrt{A^\dagger A}$ denotes the trace norm. Unlike the ideal phase-known case, the discrimination limit under phase diffusion depends not only on the available signal energy but also on the strength of the TLO and the phase-noise statistics. Under the fixed total-energy constraint, the Helstrom bound can therefore be expressed as $P_{\rm Hel}^{\rm TLO}(N_{\rm tot},f_{\rm LO},\sigma)$.

To determine the best achievable discrimination performance for a given total mean photon number and phase-diffusion strength, we further optimize the TLO energy fraction according to
\begin{equation}
    P_{\rm Hel}^{\rm TLO,opt}(N_{\rm tot},\sigma)
    =\min_{0\leq f_{\rm LO}\leq1}
    P_{\rm Hel}^{\rm TLO}
    (N_{\rm tot},f_{\rm LO},\sigma).
\end{equation}
The corresponding optimal energy fraction is defined as
\begin{equation}
f_{\rm LO}^{\star}
=\arg \min_{0\leq f_{\rm LO}\leq1}
P_{\rm Hel}^{\rm TLO}
(N_{\rm tot},f_{\rm LO},\sigma).
\end{equation}

\begin{figure}[htbp]
    \centering
    \includegraphics{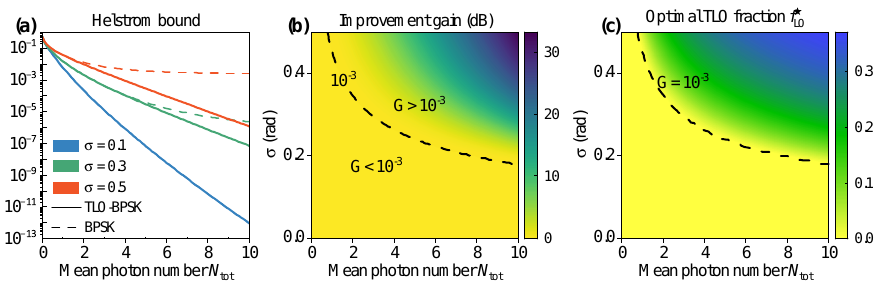}
    \caption{
        Helstrom bounds, discrimination gain, and optimal energy allocation for TLO-BPSK under phase diffusion. (a) Helstrom bounds of TLO-BPSK (solid curves) and conventional BPSK (dashed curves) as a function of the total mean photon number $N_{\rm tot}$ for $\sigma=0.1$, $0.3$, and $0.5$. (b) Discrimination gain $\rm G = 10 \log_{10}\left(P_{\rm Hel}^{\rm BPSK} / P_{\rm Hel}^{\rm TLO}\right)$ of optimized TLO-BPSK over conventional BPSK in the $(N_{\rm tot},\sigma)$ parameter space. (c) Optimal TLO energy fraction $f_{\rm LO}^{\star}$ under the fixed total-energy constraint. The black dashed curves in (b) and (c) indicate the contour of $G=10^{-3}\,\mathrm{dB}$, separating regions of negligible and non-negligible discrimination gain according to the adopted numerical threshold.
    }
    \label{fig:opt_f_LO_min_HB}
\end{figure}
Figure~\ref{fig:opt_f_LO_min_HB}(a) compares the Helstrom bounds of conventional BPSK and TLO-BPSK under different phase-diffusion strengths. Since conventional BPSK corresponds to the limiting case of $f_{\rm LO}=0$, optimizing the TLO energy fraction guarantees that the Helstrom bound of TLO-BPSK is no higher than that of conventional BPSK under the same total photon-number constraint. For weak phase diffusion ($\sigma=0.1$), the two bounds nearly coincide, indicating that allocating photons to the transmitted reference provides negligible discrimination benefit. As the phase-diffusion strength and total mean photon number increase, the advantage of TLO-BPSK becomes increasingly pronounced. This improvement originates from the preservation of the signal–TLO relative phase under common phase diffusion, which provides additional information for quantum-state discrimination.
Fig.~\ref{fig:opt_f_LO_min_HB}(b) quantifies the discrimination gain of optimized TLO-BPSK over conventional BPSK in the $(N_{\rm tot},\sigma)$ parameter space. The gain generally increases with both $N_{\rm tot}$ and $\sigma$, indicating that the introduction of a transmitted reference is particularly beneficial when conventional BPSK discrimination is severely degraded by phase uncertainty. The corresponding optimal TLO energy fraction is shown in Fig.~\ref{fig:opt_f_LO_min_HB}(c). In the weak-phase-diffusion or low-photon-number regime, the optimal energy fraction remains zero or negligible, since preserving the energy of the information-bearing signal is more beneficial than establishing a transmitted phase reference. Conversely, stronger phase diffusion and larger photon budgets favor the allocation of a greater fraction of photons to the TLO. The correspondence between Fig.~\ref{fig:opt_f_LO_min_HB}(b) and (c) reveals the trade-off between signal distinguishability and the exploitation of relative phase information under a fixed total photon-number constraint.

\section{Proposed Two-Stage Quantum-Enhanced Receiver}
\begin{figure*}[htbp]
    \centering
    \includegraphics{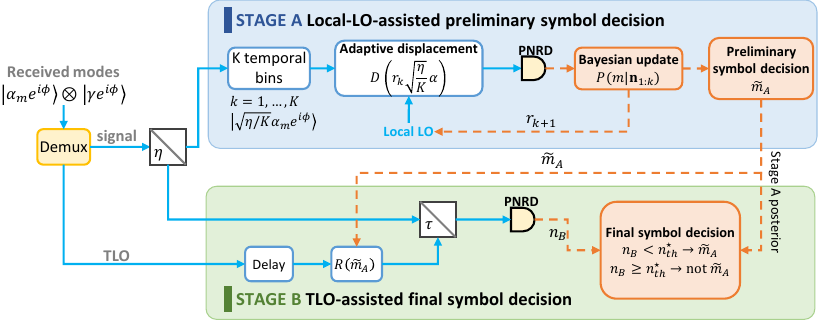}
    \caption{
        Schematic of the proposed two-stage TLO-assisted quantum-enhanced receiver. In Stage A, a fraction of the received signal is divided into $K$ partitions, each subjected to adaptive displacement and photon-number-resolving detection. Bayesian updating of the measurement outcomes provides a preliminary symbol decision. In Stage B, the transmitted local oscillator is conditionally phase-rotated according to this decision and interferes with the retained signal, followed by photon-counting detection. The common phase factor of the signal and TLO enables phase-noise-independent conditional exact nulling.
    }
    \label{fig:Sec_III_receiver_structure}
\end{figure*}

We propose a two-stage quantum-enhanced receiver for BPSK coherent-state discrimination under phase diffusion, as illustrated in Fig.~\ref{fig:Sec_III_receiver_structure}. The receiver combines adaptive displacement measurements with TLO-assisted conditional nulling to exploit both the information acquired through photon counting and the phase correlation between the signal and the transmitted reference. Specifically, the received information-bearing signal is divided into two portions. The first portion is processed by Stage A, where sequential adaptive displacement and photon-number-resolving detection (PNRD) are employed to obtain a preliminary symbol decision through Bayesian inference. The remaining signal is retained for Stage B, where it interferes with the TLO after a symbol-dependent phase rotation. By exploiting the common phase fluctuation experienced by the signal and TLO, Stage B realizes conditional exact nulling without explicit carrier-phase estimation. The final symbol decision is determined jointly by the preliminary decision and the photon-counting outcome of Stage B.

Following Eq.~\eqref{eq:input_phaseDiffuse_pure}, the received signal and TLO, conditioned on a common random phase $\phi$, are described by the coherent states $\ket{\alpha_m e^{i\phi}}$ and $\ket{\gamma e^{i\phi}}$, respectively, where $\alpha_m=s_m\alpha$, $s_m=(-1)^{m+1}$, and $m\in\{0,1\}$. The signal is first divided by a lossless beam splitter with transmissivity $\eta$, yielding
\begin{equation}
    \ket{\alpha_m e^{i\phi}}
    \longrightarrow
    \ket{\sqrt{\eta}\alpha_m e^{i\phi}}_{\rm A}
    \otimes
    \ket{\sqrt{1-\eta}\alpha_m e^{i\phi}}_{\rm B}.
    \label{eq:input_stage_A_B}
\end{equation}
Here, $0\leq\eta\leq1$ specifies the fraction of signal energy allocated to Stage A. A larger $\eta$ provides more photons for preliminary discrimination but leaves fewer signal photons for the final measurement in Stage B. Thus, the energy distribution between the two stages directly affects the overall discrimination performance.

Under the fixed total mean photon-number constraint introduced in Sec.~II, the energies allocated to Stage A, Stage B, and the TLO are given by
\begin{equation}
    N_{\rm A}=\eta(1-f_{\rm LO})N_{\rm tot},\ 
    N_{\rm B}=(1-\eta)(1-f_{\rm LO})N_{\rm tot},\ 
    N_{\rm LO}=f_{\rm LO}N_{\rm tot},
    \label{eq:receiver_energy_allocation}
\end{equation}
which satisfy $N_{\rm A}+N_{\rm B}+N_{\rm LO}=N_{\rm tot}$. 

\subsection{Stage A: Adaptive Displacement and Bayesian Symbol Inference}
In Stage A, the allocated signal is equally divided into $K$ temporal or spatial modes,
\begin{equation}
    \ket{\sqrt{\eta}\alpha_m e^{i\phi}}_{\rm A}
    \longrightarrow
    \bigotimes_{k=1}^{K}
    \ket{a_m e^{i\phi}}_k,
    \qquad
    a_m=s_m a,\quad
    a=\sqrt{\frac{\eta}{K}}\alpha.
    \label{eq:stage_a_partitions}
\end{equation}
The receiver sequentially measures these partitions using adaptive coherent displacement followed by PNRD. At the $k$-th step, a real-valued displacement $D(r_k a)$ is applied using an independently generated LO, where $r_k\in\{-1,+1\}$ denotes the displacement direction. The direction is adaptively selected according to the photon-counting outcomes obtained from the preceding partitions. For equiprobable BPSK symbols, the initial direction can be chosen as $r_1=+1$ without loss of generality.

Let $\mathbf n_{k-1}=(n_1,\ldots,n_{k-1})$ denote the measurement record before the $k$-th partition. After displacement, the corresponding coherent state becomes $\ket{a_m e^{i\phi}+r_k a}$, with mean photon number
\begin{equation}
    \lambda_m^{(k)}(\phi,\mathbf n_{k-1})
    =\left|a_m e^{i\phi}+r_k a\right|^2
    =a^2\left|s_m e^{i\phi}+r_k\right|^2
    =2a^2\left[1+s_m r_k\cos\phi\right].
    \label{eq:stage_a_mean_count}
\end{equation}
We consider a PNRD with finite photon-number resolution $M\geq1$. Its measurement outcome is denoted by $n\in\{0,1,\ldots,M\}$, where $n=M$ represents the saturated outcome corresponding to $M$ or more incident photons. For an incident coherent state with mean photon number $\lambda$, the detection probability is
\begin{equation}
    P_M(n|\lambda)=
    \begin{cases}
    e^{-\lambda}\dfrac{\lambda^n}{n!},
    &n=0,\ldots,M-1,\\
    1-\displaystyle\sum_{j=0}^{M-1}
    e^{-\lambda}\dfrac{\lambda^j}{j!},
    &n=M.
    \end{cases}
    \label{eq:pnrd_probability}
\end{equation}

Consequently, the conditional likelihood of obtaining outcome $n_k$ at the $k$-th step is
\begin{equation}
    L_k(n_k|m,\phi,\mathbf n_{k-1})
    =
    P_M\left(
    n_k|\lambda_m^{(k)}(\phi,\mathbf n_{k-1})
    \right),
    \label{eq:likelihood_k}
\end{equation}
where $\mathbf n_0$ denotes the empty measurement record.

To incorporate both the discrete symbol uncertainty and the continuous phase uncertainty, we introduce the joint posterior density $p_k(m,\phi|\mathbf n_k)$ after the first $k$ measurements. Starting from the prior distribution $p_0(m,\phi)=\pi_m p_\Phi(\phi)$, where $\pi_0=\pi_1=1/2$, the posterior is recursively updated according to Bayes' rule,
\begin{equation}
    p_k(m,\phi|\mathbf n_k)
    =
    \frac{
    p_{k-1}(m,\phi|\mathbf n_{k-1})
    L_k(n_k|m,\phi,\mathbf n_{k-1})
    }{
    P(n_k|\mathbf n_{k-1})
    },
    \label{eq:posterior_k}
\end{equation}
with the normalization factor
\begin{equation}
    P(n_k|\mathbf n_{k-1})
    =\sum_{j=0}^{1}\int_{-\infty}^{+\infty}
    p_{k-1}(j,\varphi|\mathbf n_{k-1})
    \times L_k(n_k|j,\varphi,\mathbf n_{k-1})
    {\rm d}\varphi.
    \label{eq:stage_a_normalizer}
\end{equation}
Then, the phase uncertainty is marginalized to obtain the posterior probability of each BPSK symbol,
\begin{equation}
    p_k(m|\mathbf n_k)
    =
    \int_{-\infty}^{+\infty}
    p_k(m,\phi|\mathbf n_k){\rm d}\phi.
    \label{eq:marginal_Posterior_m_k}
\end{equation}

The maximum-a-posteriori (MAP) symbol estimate after the $k$-th measurement is then
\begin{equation}
    \tilde m_k
    =\arg\max_{m\in\{0,1\}}
    p_k(m|\mathbf n_k).
\end{equation}
To null the currently most probable hypothesis, the displacement direction for the subsequent partition is selected as
\begin{equation}
    r_{k+1}=(-1)^{\tilde m_k},
    \qquad k=1,\ldots,K-1.
    \label{eq:stage_a_direction_update}
\end{equation}
After all $K$ partitions have been measured, Stage A produces the preliminary symbol decision
\begin{equation}
    \tilde m_{\rm A}
    =\tilde m_K
    =\arg\max_{m\in{0,1}}
    p_K(m|\mathbf n_K).
    \label{eq:stage_a_predecision}
\end{equation}

We next evaluate the average error probability associated with this preliminary decision. For a given symbol $m$ and phase realization $\phi$, the likelihood of a complete measurement record $\mathbf n_K=(n_1,\ldots,n_K)$ is
\begin{equation}
    L_{\rm A}(\mathbf n_K|m,\phi)
    =
    \prod_{k=1}^{K}
    L_k(n_k|m,\phi,\mathbf n_{k-1}).
    \label{eq:stage_a_joint_likelihood}
\end{equation}
Then, the phase-averaged likelihood is given by
\begin{equation}
    L_{\rm A}(\mathbf n_K|m)
    =
    \int_{-\infty}^{+\infty}
    p_\Phi(\phi)
    L_{\rm A}(\mathbf n_K|m,\phi)
    {\rm d}\phi.
    \label{eq:stage_a_marginal_likelihood}
\end{equation}
Using the MAP decision rule, the average preliminary symbol error probability is
\begin{equation}
    P_{{\rm A},e}
    =\sum_{\mathbf n_K}
    \min\{
        \pi_0L_{\rm A}(\mathbf n_K|0),
        \pi_1L_{\rm A}(\mathbf n_K|1)
    \},
    \label{eq:stage_a_error_probability}
\end{equation}
where the summation extends over all possible photon-counting records. For fixed $K$, $M$, and $\sigma$, the preliminary error probability depends on the allocated signal energy $N_{\rm A}$ through $a^2=N_{\rm A}/K$. We therefore denote it by $P_{{\rm A},e}(N_{\rm A};\sigma,K,M)$ in the subsequent analysis.

\subsection{Stage B: TLO-Assisted Conditional Exact Nulling}
Stage B exploits the preserved relative phase between the signal and TLO to perform a conditional nulling measurement that is insensitive to their common phase fluctuation. The retained signal is described by $\ket{\sqrt{1-\eta}\alpha_m e^{i\phi}}$, while the TLO is initially in the state $\ket{\gamma e^{i\phi}}$.

Based on the preliminary decision $\tilde m_{\rm A}$, a phase rotation of $\tilde m_{\rm A}\pi$ is applied to the TLO, giving
\begin{equation}
    R(\tilde m_{\rm A}\pi)
    \ket{\gamma e^{i\phi}}
    =
    \ket{(-1)^{\tilde m_{\rm A}}
    \gamma e^{i\phi}}.
    \label{eq:mode1_tlo_rotation}
\end{equation}
The phase-rotated TLO is subsequently interfered with the retained signal using a beam splitter with transmissivity $\tau$. Adopting the output-mode convention $\hat c=\sqrt{\tau}\hat a+\sqrt{1-\tau}\hat b$, the coherent amplitude at the monitored output port is
\begin{equation}
    \zeta_{\rm B}
    =\sqrt{\tau(1-\eta)}
    s_m\alpha e^{i\phi}
    +\sqrt{1-\tau}
    (-1)^{\tilde m_{\rm A}}
    \gamma e^{i\phi}.
    \label{eq:mode1_output_amplitude}
\end{equation}
For convenience, we define the nonnegative effective amplitudes
\begin{equation}
    X=\sqrt{\tau(1-\eta)}\alpha,
    \quad
    Y=\sqrt{1-\tau}\gamma.
    \label{eq:mode1_effective_amplitudes}
\end{equation}
Then, the output amplitude can be rewritten as
\begin{equation}
    \zeta_{\rm B}
    =
    \left[
    s_mX-s_{\tilde m_{\rm A}}Y
    \right]e^{i\phi}.
    \label{eq:zeta_B_perfect_xi}
\end{equation}
When $\tilde m_{\rm A}=m$, the output amplitude and its corresponding mean photon number are
\begin{equation}
    \zeta_{{\rm B},c}
    =s_m(X-Y)e^{i\phi},\ 
    \lambda_{{\rm B},c}
    =(X-Y)^2.
    \label{eq:lambda_c_B_1}
\end{equation}
In contrast, when $\tilde m_{\rm A}\neq m$, we have $s_{\tilde m_{\rm A}}=-s_m$, resulting in
\begin{equation}
    \zeta_{{\rm B},e}
    =s_m(X+Y)e^{i\phi},\ 
    \lambda_{{\rm B},e}
    =(X+Y)^2.
    \label{eq:lambda_e_B_1}
\end{equation}
An important consequence of Eqs.~\eqref{eq:lambda_c_B_1} and \eqref{eq:lambda_e_B_1} is that both mean photon numbers are independent of the random phase $\phi$. Because the signal and TLO experience the same phase fluctuation, the common phase factor can be factored out of their interference amplitude and disappears when its squared modulus is evaluated. Thus, unlike the displacement measurements in Stage A, the interference statistics in Stage B are insensitive to common phase diffusion under the assumed noise model.

We adopt a conditional exact-nulling configuration in which the monitored output is the vacuum state whenever the preliminary decision is correct. This requires $X=Y$, yielding the beam-splitter transmissivity
\begin{equation}
    \tau
    =
    \frac{\gamma^2}
    {(1-\eta)\alpha^2+\gamma^2}
    =
    \frac{N_{\rm LO}}{N_{\rm B}+N_{\rm LO}}.
    \label{eq:mode1_tau_nulling}
\end{equation}
Under this condition, the two output mean photon numbers reduce to
\begin{equation}
    \lambda_{{\rm B},c}=0,\quad 
    \lambda_{{\rm B},e}
    =4X^2
    =\frac{4(1-\eta)\alpha^2\gamma^2}
    {(1-\eta)\alpha^2+\gamma^2}
    =\frac{4N_{\rm B}N_{\rm LO}}
    {N_{\rm B}+N_{\rm LO}}.
    \label{eq:mode1_nulling_means}
\end{equation}
Therefore, a correct preliminary decision produces no photons at the monitored output, whereas an incorrect preliminary decision results in a coherent state with mean photon number $\lambda_{{\rm B},e}$. This distinction holds for any realization of the common random phase $\phi$.

Since Stage B only needs to distinguish a vacuum output from a nonvacuum coherent state, an ideal on--off single-photon detector (SPD) is sufficient. The no-click and click probabilities for a coherent state with mean photon number $\lambda$ are
\begin{equation}
    P_{\rm off}(\lambda)=e^{-\lambda},
    \qquad
    P_{\rm on}(\lambda)=1-e^{-\lambda}.
    \label{eq:mode1_spd_statistics}
\end{equation}
The final symbol decision follows the rule
\begin{equation}
    \tilde m_{\rm final}
    =
    \begin{cases}
    \tilde m_{\rm A},&\text{no click},\\
    1-\tilde m_{\rm A},&\text{click}.
    \end{cases}
    \label{eq:mode1_decision_rule}
\end{equation}
This rule is consistent with the MAP criterion.

Under ideal conditional exact nulling, a final decision error can occur only when Stage A makes an incorrect preliminary decision and Stage B fails to register a photon. Since $\lambda_{{\rm B},e}$ is independent of both the common phase and the Stage A measurement record, the average error probability factorizes as
\begin{equation}
    P_e=P_{{\rm A},e}
    P_{\rm off}(\lambda_{{\rm B},e})
    =P_{{\rm A},e}
    \exp\left[
    -\frac{4(1-\eta)\alpha^2\gamma^2}
    {(1-\eta)\alpha^2+\gamma^2}
    \right]
    =P_{{\rm A},e}
    \exp\left[
    -\frac{4N_{\rm B}N_{\rm LO}}
    {N_{\rm B}+N_{\rm LO}}
    \right].
    \label{eq:mode1_error_probability}
\end{equation}
Equation~\eqref{eq:mode1_error_probability} provides a compact analytical expression for the error performance of the proposed two-stage receiver. The first factor represents the preliminary discrimination error accumulated in Stage A, while the exponential factor characterizes the probability that Stage B fails to correct an incorrect preliminary decision.

\subsection{Optimal Energy Allocation}
The error probability in Eq.~\eqref{eq:mode1_error_probability} depends on how the fixed total photon budget is distributed among Stage A, Stage B, and the TLO.

Given the Stage A energy $N_{\rm A}$, the error probability of Stage A $P_{{\rm A},e}(N_{\rm A};\sigma,K,M)$ is independent of the remaining energy (the Stage B energy $N_{\rm B}$ and the TLO energy $N_{\rm LO}$). Therefore, minimizing the overall error probability is equivalent to maximizing
\begin{equation}
    \lambda_{{\rm B},e}
    =
    \frac{4N_{\rm B}N_{\rm LO}}
    {N_{\rm B}+N_{\rm LO}},
\end{equation}
subject to the remaining energy constraint
\begin{equation}
    N_{\rm B}+N_{\rm LO}
    =N_{\rm tot}-N_{\rm A}.
\end{equation}
Applying the arithmetic--geometric mean inequality,
\begin{equation}
    4N_{\rm B}N_{\rm LO}
    \leq(N_{\rm B}+N_{\rm LO})^2,
\end{equation}
we obtain
\begin{equation}
    \lambda_{{\rm B},e}
    \leq N_{\rm B}+N_{\rm LO}
    =N_{\rm tot}-N_{\rm A}.
\end{equation}
Therefore, the optimal energy allocation is
\begin{equation}
    N_{\rm B}^{\star}
    =N_{\rm LO}^{\star}
    =\frac{N_{\rm tot}-N_{\rm A}}{2}.
    \label{eq:mode1_B_energy_opt}
\end{equation}
Substituting this allocation into Eq.~\eqref{eq:mode1_tau_nulling} gives the optimal beam-splitter transmissivity $\tau^\star=1/2$.
Thus, for a fixed $N_{\rm A}$, the error probability is minimized when the remaining signal and TLO have equal mean photon numbers and interfere at a balanced beam splitter.

Consequently, the receiver error probability reduces to
\begin{equation}
P_e(N_{\rm A})
=
P_{{\rm A},e}(N_{\rm A};\sigma,K,M)
\exp[-(N_{\rm tot}-N_{\rm A})].
\label{eq:mode1_reduced_pe}
\end{equation}
The original two-parameter energy-allocation problem is therefore reduced to a one-dimensional optimization over $N_{\rm A}$. The minimum achievable error probability within the proposed receiver architecture is
\begin{equation}
    P_e^\star(N_{\rm tot};\sigma,K,M) =
    \min_{0\leq N_{\rm A}\leq N_{\rm tot}}
    \left\{
    P_{{\rm A},e}(N_{\rm A};\sigma,K,M)
    e^{-(N_{\rm tot}-N_{\rm A})}
    \right\}.
    \label{eq:mode1_global_opt}
\end{equation}

\section{Receiver Performance under Common Phase Diffusion}
In this section, we numerically evaluate the error performance and optimal energy allocation of the proposed TLO-assisted receiver under common Gaussian phase diffusion. Stage A consists of $K=4$ adaptive displacement and PNRD partitions, with photon-number resolutions $M=1,2,3$, while Stage B employs TLO-assisted conditional exact nulling followed by on--off detection. All simulations assume ideal detection efficiency and zero dark counts. 
For comparison, we consider a $(K+1)$-partition adaptive PNRD receiver for conventional coherent BPSK without TLO. Both receivers are evaluated under identical total transmitted mean photon numbers and phase-diffusion conditions. The proposed receiver is optimized by minimizing its average symbol error probability with respect to the Stage A energy $N_{\rm A}$, from which the optimal TLO energy fraction and signal splitting ratio are determined.

\subsection{Discrimination Performance}
\begin{figure*}[htbp]
    \centering
    \includegraphics{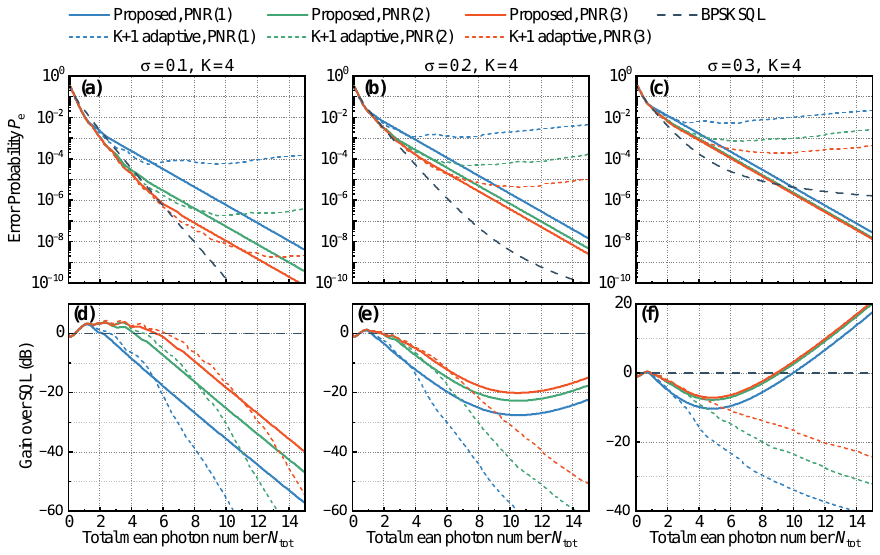}
    \caption{
    Average symbol error probability and performance gain over the BPSK SQL under Gaussian phase diffusion. The three columns correspond to phase-diffusion strengths $\sigma=0.1$, $0.2$, and $0.3$, respectively. Panels (a)--(c) compare the error probabilities of the proposed TLO-assisted receiver (solid lines), the conventional $(K+1)$-partition adaptive PNRD receiver (short-dashed lines), and the BPSK SQL \cite{Phase_Diffusion_03} (long-dashed lines) as functions of the total mean photon number $N_{\rm tot}$, with $K=4$. Panels (d)--(f) show the corresponding performance gains of the two receivers relative to the BPSK SQL, defined as $G=10\log_{10}(P_e^{\rm SQL}/P_e)$, where positive values indicate performance beyond the homodyne SQL. Different colors represent photon-number resolutions $M=1,2,3$.
    }
    \label{fig:Sec_III_error_prob}
\end{figure*}

Figure~\ref{fig:Sec_III_error_prob} compares the discrimination performance of the proposed receiver, the conventional $(K+1)$-partition adaptive receiver, and the BPSK SQL \cite{Phase_Diffusion_03} for phase-diffusion strengths $\sigma=0.1$, $0.2$, and $0.3$. The performance gain relative to the SQL is quantified by $G=10\log_{10}\left(P_e^{\rm SQL}/P_e\right),$
where $P_e$ denotes the error probability of the receiver under consideration. Positive values of $G$ indicate an improvement over conventional homodyne detection.

In the low-photon-number regime, the two photon-counting receivers exhibit comparable discrimination performance, with the conventional adaptive receiver showing a slight advantage under certain conditions. This behavior arises from the limited photon budget available for TLO-assisted detection. When allocating energy to the transmitted reference provides insufficient discrimination benefit, the optimal configuration assigns all available photons to Stage A, effectively reducing the proposed architecture to a $K$-partition adaptive receiver. The conventional receiver can then benefit from its additional PNRD partition.

As $N_{\rm tot}$ increases, the performance difference between the two photon-counting receivers becomes more pronounced. The error probability of the conventional adaptive receiver tends to saturate or even increase at higher photon numbers. This behavior can be attributed to the combined effects of phase mismatch and finite photon-number resolution. In particular, the unknown phase offset between the received signal and the independently generated LO results in residual photons even when the displacement direction corresponds to the correct hypothesis. As the signal energy increases, the photon-counting distributions associated with the two hypotheses may become increasingly concentrated in the saturated detection outcomes, thereby reducing their distinguishability.

In contrast, the proposed receiver achieves a sustained reduction in error probability by exploiting the preserved phase relationship between the signal and TLO. Under common phase diffusion, the photon-counting statistics of Stage B are independent of the instantaneous random phase. Increasing the energy allocated to the TLO-assisted measurement therefore enhances the probability of correcting an erroneous preliminary decision without introducing additional sensitivity to the common phase fluctuation.

The lower panels of Fig.~\ref{fig:Sec_III_error_prob} further reveal the performance relative to the homodyne SQL. For $\sigma=0.1$ and $0.2$, although the proposed receiver substantially outperforms the conventional adaptive receiver at sufficiently high photon numbers, its performance remains inferior to the SQL in the high-energy region considered. For $\sigma=0.3$, however, the proposed receiver surpasses both benchmarks as the total photon number increases, achieving a gain approaching $20$~dB over the SQL at $N_{\rm tot}=15$. These results indicate that the benefit of TLO-assisted detection becomes particularly significant when phase diffusion severely limits conventional phase-sensitive measurements.

Increasing the photon-number resolution generally improves the performance of both photon-counting receivers by reducing information loss associated with detector saturation. However, the performance difference among the proposed receiver curves for different values of $M$ becomes less pronounced as the phase-diffusion strength increases, suggesting that TLO-assisted correction plays an increasingly dominant role under stronger phase uncertainty.

\subsection{Optimal Energy Allocation}
\begin{figure*}[htbp]
    \centering
    \includegraphics{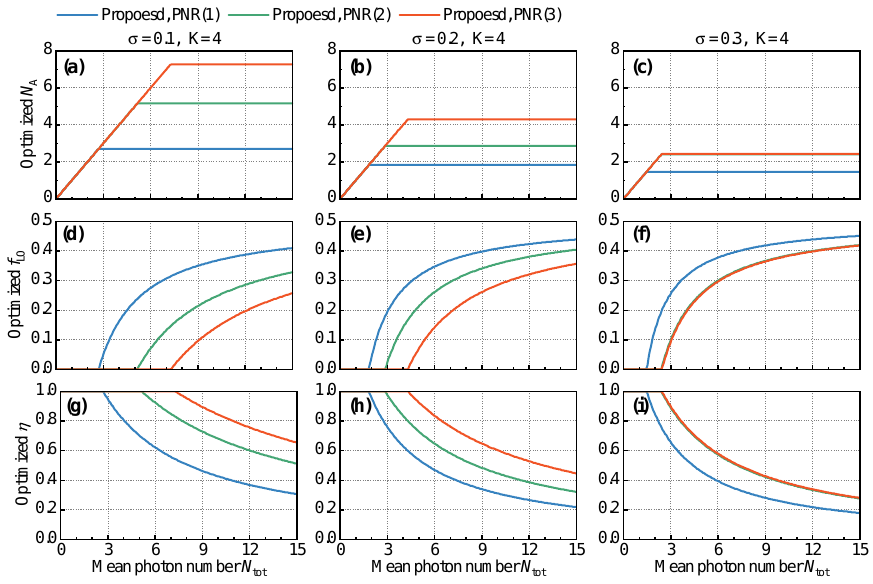}
    \caption{
    Optimal energy allocation of the proposed TLO-assisted receiver with $K=4$ under common Gaussian phase diffusion. The three columns correspond to $\sigma=0.1$, $0.2$, and $0.3$, respectively. Panels (a)--(c) show the optimal mean photon number $N_{\rm A}^{\star}$ allocated to Stage A; panels (d)--(f) show the optimal TLO energy fraction $f_{\rm LO}^{\star}$; and panels (g)--(i) show the optimal signal splitting ratio $\eta^{\star}$, all as functions of the total mean photon number $N_{\rm tot}$. Different colors correspond to photon-number resolutions $M=1,2,3$. All parameters are optimized to minimize the overall average symbol error probability.
    }
    \label{fig:Sec_III_opt_para}
\end{figure*}
Fig.~\ref{fig:Sec_III_opt_para} presents the optimal Stage A energy $N_{\rm A}^{\star}$, TLO energy fraction $f_{\rm LO}^{\star}$, and signal splitting ratio $\eta^{\star}$ for different phase-diffusion strengths and photon-number resolutions.
As shown in Figs.~\ref{fig:Sec_III_opt_para}(a)--(c), the optimal Stage A energy initially increases linearly with $N_{\rm tot}$, satisfying $N_{\rm A}^{\star}=N_{\rm tot}$.
In this regime, the optimal parameters are $f_{\rm LO}^{\star}=0$ and $\eta^{\star}=1$, indicating that allocating the entire photon budget to preliminary discrimination is more beneficial than introducing a transmitted reference. Beyond a certain photon-number threshold, however, $N_{\rm A}^{\star}$ remains constant, and additional photons are allocated to the TLO-assisted measurement in Stage B.

This behavior follows directly from the error-probability expression derived in Sec.~III. Under the optimal energy-matching condition $N_{\rm B}=N_{\rm LO}$, the overall error probability can be rewritten as
\begin{equation}
    P_e(N_{\rm A})
    =
    P_{{\rm A},e}(N_{\rm A};\sigma,K,M)
    e^{N_{\rm A}}e^{-N_{\rm tot}}.
    \label{eq:Sec_IV_Pe_reformulated}
\end{equation}
For fixed $\sigma$, $K$, and $M$, minimizing $P_e$ is equivalent to minimizing the function $P_{{\rm A},e}(N_{\rm A};\sigma,K,M)e^{N_{\rm A}}$ over $0\leq N_{\rm A}\leq N_{\rm tot}$. Since this function does not explicitly depend on $N_{\rm tot}$, the optimal Stage A energy becomes independent of the total photon budget once the latter exceeds the energy $N_{\rm A}^{\infty}$ at which the global minimum is attained. Consequently, for $N_{\rm tot}\geq N_{\rm A}^{\infty}$, the optimized error probability follows
\begin{equation}
    P_e^{\star}
    =
    C(\sigma,K,M)e^{-N_{\rm tot}},
    \label{eq:Sec_IV_asymptotic_Pe}
\end{equation}
where $C(\sigma,K,M) = P_{{\rm A},e}(N_{\rm A}^{\infty};\sigma,K,M) e^{N_{\rm A}^{\infty}}$
is independent of $N_{\rm tot}$. This exponential scaling explains the linear decrease of the error probability on the semilogarithmic plots in Figs.~\ref{fig:Sec_III_error_prob}(a)--(c) after the optimal Stage A energy reaches its plateau.

The plateau value depends on both the phase-diffusion strength $\sigma$ and the photon-number resolution $M$. For a given $\sigma$, higher PNRD resolution generally increases the optimal Stage A energy, as more detailed photon-counting outcomes enable more effective utilization of additional signal photons. Conversely, increasing $\sigma$ reduces the optimal Stage A energy because phase uncertainty diminishes the benefit of allocating additional photons to the phase-sensitive preliminary measurement. For $\sigma=0.3$, the optimal allocations for $M=2$ and $M=3$ nearly coincide, indicating that further improvement in photon-number resolution has little effect on the optimal energy distribution under these conditions.

The corresponding optimal TLO energy fractions and signal splitting ratios are shown in Figs.~\ref{fig:Sec_III_opt_para}(d)--(i). Their dependence on $N_{\rm tot}$ follows from the analytical relations
\begin{equation}
    f_{\rm LO}^{\star}
    =\frac{N_{\rm tot}-N_{\rm A}^{\star}}
    {2N_{\rm tot}},\quad
    \eta^{\star}
    =\frac{2N_{\rm A}^{\star}}
    {N_{\rm tot}+N_{\rm A}^{\star}}.
    \label{eq:Sec_IV_optimal_parameters}
\end{equation}
Once $N_{\rm A}^{\star}$ reaches its plateau, $f_{\rm LO}^{\star}$ increases toward $1/2$, whereas $\eta^{\star}$ decreases toward zero with increasing $N_{\rm tot}$.
However the absolute energy allocated to Stage A remains constant. Under the optimal energy-matching condition, the additional transmitted photons are equally distributed between the retained signal and TLO, maximizing the probability of correcting an erroneous preliminary decision in Stage B. This mechanism accounts for the sustained exponential error suppression at higher photon numbers.

\subsection{Robustness against Phase Diffusion}
\begin{figure*}[htbp]
    \centering
    \includegraphics{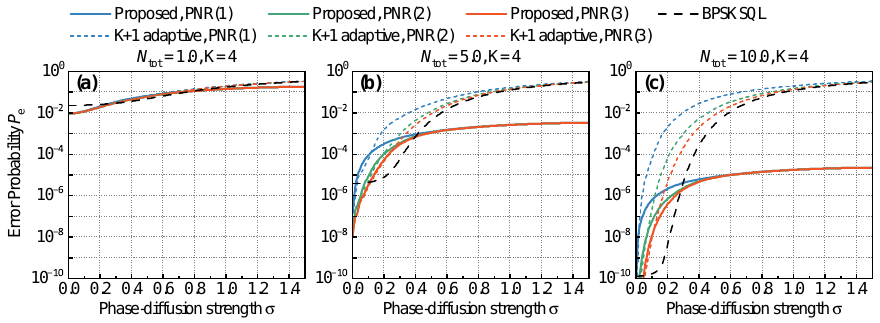}
    \caption{
    Average symbol error probability as a function of the Gaussian phase-diffusion strength $\sigma$ for total mean photon numbers (a) $N_{\rm tot}=1$, (b) $N_{\rm tot}=5$, and (c) $N_{\rm tot}=10$. The proposed TLO-assisted receiver (solid lines) is compared with the conventional $(K+1)$-partition adaptive PNRD receiver (short-dashed lines) and the BPSK SQL (long-dashed lines), where $K=4$. Different colors represent photon-number resolutions $M=1,2,3$. The proposed receiver is optimized at each operating point under the fixed total transmitted photon-number constraint.
    }
    \label{fig:Sec_III_error_vs_sigma}
\end{figure*}
To further characterize the robustness of the proposed architecture against phase uncertainty, Fig.~\ref{fig:Sec_III_error_vs_sigma} presents the error probability as a function of $\sigma$ for three representative total mean photon numbers, $N_{\rm tot}=1$, $5$, and $10$.

At $N_{\rm tot}=1$, the three schemes exhibit relatively similar performance over the investigated phase-diffusion range. Nevertheless, the proposed receiver gradually develops an advantage over both benchmarks as the phase uncertainty increases. 
Although the conventional adaptive receiver and homodyne detection can provide competitive performance under weak phase diffusion, their error probabilities increase rapidly with $\sigma$.
In contrast, the proposed receiver exhibits considerably weaker performance degradation and outperforms both benchmarks over a broader range of phase-diffusion strengths.

For example, at $\sigma=1.5$ and $M=3$, the proposed receiver achieves error probabilities of approximately $1.82\times10^{-1}$, $3.32\times10^{-3}$, and $2.24\times10^{-5}$ for $N_{\rm tot}=1$, $5$, and $10$, respectively. By comparison, the corresponding error probabilities of the conventional adaptive receiver remain on the order of $10^{-1}$, close to $0.3$. This performance separation demonstrates the increasing benefit of TLO-assisted discrimination at higher photon numbers under strong common phase diffusion.

Another notable feature is that the error-probability curves of the proposed receiver for different photon-number resolutions gradually converge as $\sigma$ increases. This behavior is consistent with the reduction in the optimal Stage A energy observed in Fig.~\ref{fig:Sec_III_opt_para}. Under strong phase diffusion, the information gained from increasing the photon-number resolution of the phase-sensitive preliminary measurement becomes limited, while the TLO-assisted conditional correction increasingly determines the overall error performance.

These results demonstrate that the proposed receiver maintains a discrimination advantage in regimes where conventional phase-sensitive measurements are severely degraded by phase diffusion. By exploiting the preserved relative phase between the signal and transmitted reference and optimizing their energy allocation, the proposed architecture achieves effective error suppression without explicit carrier-phase estimation under the assumed common-phase noise model.
 
\section{Receiver Performance under Imperfect Interference}
The analysis in Sec.~III assumes perfect interference between the retained signal and the TLO, enabling conditional exact nulling in Stage B. In practical implementations, however, imperfections in spatial, temporal, spectral, and polarization mode matching may reduce the interference visibility, thereby compromising the nulling operation \cite{SHD_xi,SHD_review_xi}. 

We introduce an interference visibility parameter $\xi_B\in[0,1]$ to characterize the imperfect mode overlap between the retained signal and the TLO in Stage B, with $\xi_B=1$ corresponding to perfect interference. Accordingly, the mean photon numbers at the monitored output port for correct and incorrect preliminary decisions become \cite{imperfect_xi_01, imperfect_xi_02}
\begin{equation}
    \lambda_{B,c}=X^2+Y^2-2\xi_BXY,\quad
    \lambda_{B,e}=X^2+Y^2+2\xi_BXY,
    \label{eq:lambda_B_imperfect_visibility}
\end{equation}
where $X$ and $Y$ are the effective amplitudes defined in Sec.~III. Although the photon-counting statistics remain independent of the common random phase $\phi$, imperfect interference prevents exact nulling even when the preliminary decision is correct.

We retain the energy allocation optimized under ideal interference conditions in Sec.~III~C, namely, $N_B=N_{\rm LO}=(N_{\rm tot} - N_A)/2,
\ \tau=\frac{1}{2}$. Under this energy allocation, Eq.~\eqref{eq:lambda_B_imperfect_visibility} reduces to
\begin{equation}
    \lambda_{B,c}=\frac{N_{\rm tot} - N_A}{2}(1-\xi_B),
    \quad
    \lambda_{B,e}=\frac{N_{\rm tot} - N_A}{2}(1+\xi_B).
    \label{eq:lambda_B_visibility_matched}
\end{equation}
Thus, imperfect interference introduces residual photons into the nominally nulled output and simultaneously reduces the mean photon number associated with an incorrect preliminary decision. Consequently, a nonzero photon count no longer unambiguously indicates an incorrect preliminary decision.

For fixed interference visibility $\xi_B$, the photon-counting statistics remain Poissonian. For $0<\xi_B<1$, the likelihood ratio for an unsaturated photon-counting outcome is
\begin{equation}
    R_{n_B} = \frac{P_{M_B}(n_B|\lambda_{B,e})}
    {P_{M_B}(n_B|\lambda_{B,c})}
    =e^{-(\lambda_{B,e}-\lambda_{B,c})}
    \left(\frac{\lambda_{B,e}}{\lambda_{B,c}}\right)^{n_B}
    =e^{-(N_{\rm tot} - N_A)\xi_B}
    \left(\frac{1+\xi_B}{1-\xi_B}\right)^{n_B},
    \label{eq:stage_B_likelihood_ratio}
\end{equation}
which increases monotonically with the detected photon number. The monotonicity of the likelihood ratio implies that the MAP decision based on the average preliminary decision probabilities is equivalent to a photon-count threshold decision. For an ideal PNRD with unlimited photon-number resolution, the optimal threshold is given by
\begin{equation}
    n_0 =
    \left\lceil
        \frac{
            (N_{\rm tot}-N_A)\xi_B
            +\ln(P_{A,c}/P_{A,e})
        }{
            \ln(1+\xi_B)-\ln(1-\xi_B)
        }
    \right\rceil,
\end{equation}
where $P_{A,c}=1-P_{A,e}$.
For a finite-resolution PNRD, the saturated outcome $n_B=M_B$ represents all photon counts greater than or equal to $M_B$. Accordingly, the optimal photon-count threshold is
\begin{equation}
    n_{\rm th}^{\star} =
    \begin{cases}
        \min\{n_0,M_B\},
        & R_{M_B} \geq P_{A,c}/P_{A,e},\\
        M_B+1,
        & R_{M_B} < P_{A,c}/P_{A,e}.
    \end{cases}
    \label{eq:threshold_decision}
\end{equation}
Here, $n_{\rm th}^{\star}=M_B+1$ corresponds to retaining
the preliminary decision irrespective of the Stage B
measurement outcome, since the saturated detection
event provides insufficient evidence to reverse the
preliminary decision.
Consequently, the overall average error probability
is given by
\begin{equation}
    P_e =
    P_{A,e}P_{M_B}(n<n_{\rm th}^{\star}|\lambda_{B,e})
    +
    (1-P_{A,e})P_{M_B}(n\geq n_{\rm th}^{\star}|\lambda_{B,c}).
\end{equation}
In particular, when $n_{\rm th}^{\star}=M_B+1$, the overall error probability reduces to $P_{A,e}$, 
\begin{equation}
    P_e^\star \leq P_{A,e} \Leftrightarrow R_{M_B} \geq \frac{1 - P_{A,e}}{P_{A,e}}.
\end{equation}
Therefore, the optimized threshold strategy ensures that the final discrimination performance is never inferior to that of the preliminary decision.

\begin{figure*}[htbp]
    \centering
    \includegraphics{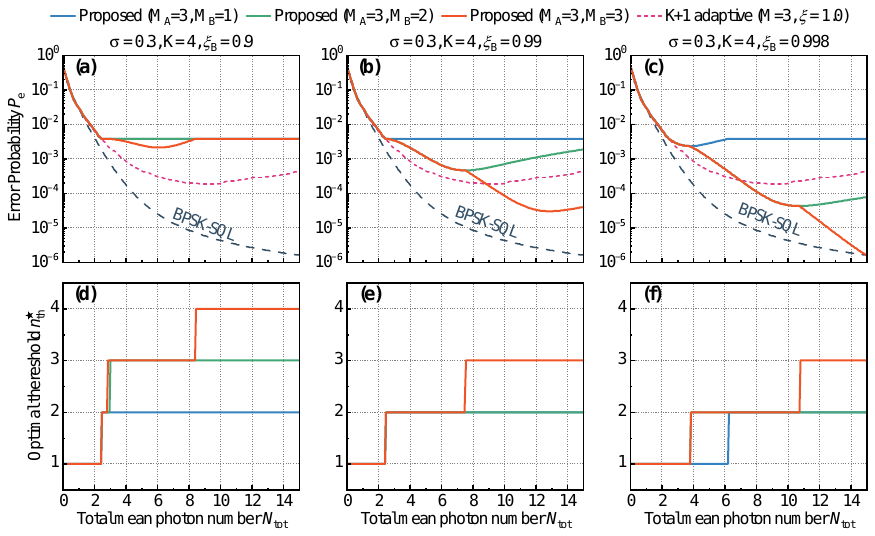}
    \caption{
        Discrimination performance of the proposed receiver under imperfect interference for different photon-number resolutions in Stage B. Panels (a)–(c) show the average error probabilities as functions of the total mean photon number $N_{\rm tot}$ for interference visibilities $\xi_B=0.9$, $0.99$, and $0.998$, respectively. Panels (d)–(f) show the corresponding optimal photon-count thresholds $n_{\rm th}^{\star}$. The photon-number resolution in Stage A is fixed at $M_A=3$, while that in Stage B is varied as $M_B=1$, $2$, and $3$. The threshold $n_{\rm th}^{\star}=M_B+1$ corresponds to retaining the preliminary decision irrespective of the Stage B measurement outcome. The phase-diffusion strength and the number of Stage A partitions are fixed at $\sigma=0.3$ and $K=4$, respectively. The conventional $(K+1)$-partition adaptive receiver with perfect interference ($\xi=1$) and photon-number resolution $M=3$, together with the BPSK SQL, serves as a performance benchmark.
    }
    \label{fig:xi_error_prob}
\end{figure*}
Figure~\ref{fig:xi_error_prob} illustrates the discrimination performance of the proposed receiver under imperfect interference in Stage B. To isolate the effect of photon-number resolution in Stage B, we fix $M_A=3$ and vary $M_B$ from 1 to 3, while retaining the energy allocation optimized under perfect interference. For comparison, the conventional $(K+1)$-partition adaptive receiver is evaluated under the same phase-diffusion conditions but with perfect interference.

As shown in Figs.~\ref{fig:xi_error_prob}(a)–(c), the error probabilities for different $M_B$ coincide in the low-photon-number regime, where a unit threshold is optimal. As $N_{\rm tot}$ increases, residual photons arising from imperfect nulling increase the probability of erroneously reversing correct preliminary decisions. Higher photon-number resolution enables larger decision thresholds, thereby suppressing erroneous reversals at the expense of a reduced probability of correcting incorrect preliminary decisions. The separation of the error-probability curves is directly associated with the threshold transitions in Figs.~\ref{fig:xi_error_prob}(d)–(f), demonstrating the contribution of photon-number resolution in Stage B to mitigating imperfect interference.

When the optimal threshold reaches $M_B+1$, even a saturated photon-counting outcome provides insufficient evidence to reverse the preliminary decision. Consequently, the final error probability reduces to $P_{A,e}$. Since the optimal Stage A energy remains constant in the high-photon-number regime, the error probability exhibits a plateau. Increasing the photon-number resolution extends the operating range over which Stage B provides effective error correction.

The achievable discrimination advantage strongly depends on the interference visibility. For $\xi_B=0.9$, all three photon-number resolutions eventually yield the same error-probability plateau, remaining inferior to the conventional adaptive receiver at high photon numbers. For $\xi_B=0.99$, the proposed receiver with $M_B=3$ outperforms the conventional adaptive receiver over a broad high-photon-number range. As the visibility further increases to $\xi_B=0.998$, both $M_B=2$ and $M_B=3$ provide a discrimination advantage over the conventional adaptive receiver at sufficiently high photon numbers, with the latter ($1.58\times10^{-6}$) slightly below the BPSK SQL ($1.63\times10^{-6}$).

These results demonstrate that photon-number-resolving detection combined with threshold optimization can substantially mitigate the performance degradation induced by imperfect interference, allowing the proposed receiver to retain a discrimination advantage even over a conventional adaptive receiver operating under perfect interference. Nevertheless, the observed error-probability plateaus arise from the energy allocation optimized under perfect interference and do not represent fundamental discrimination limits under imperfect interference.

\section{Conclusion}
In this work, we investigated the discrimination of TLO-assisted BPSK coherent states under common phase diffusion and a fixed total transmitted photon-number constraint. The fundamental discrimination limit was characterized by the Helstrom bound, revealing the trade-off between signal distinguishability and the exploitation of relative phase information. We proposed a two-stage quantum-enhanced receiver that combines adaptive displacement and photon-number-resolving detection in Stage A with TLO-assisted conditional nulling and photon-number-resolving detection in Stage B. By exploiting the preserved relative phase between the signal and TLO, the photon-counting statistics in Stage B are independent of the common random phase, enabling conditional error correction without explicit carrier-phase estimation.

Under perfect interference, we analytically established that equal energy allocation between the retained signal and TLO minimizes the overall error probability for a given Stage A energy within the conditional nulling configuration, thereby reducing the energy-allocation problem to a one-dimensional optimization. Numerical results demonstrate that the proposed receiver can outperform both the conventional $(K+1)$-partition adaptive receiver and the BPSK homodyne SQL, particularly under strong phase diffusion. Once the optimal Stage A energy reaches a plateau, the optimized error probability decreases exponentially with the total transmitted mean photon number.

We further investigated the impact of imperfect interference between the retained signal and TLO. Increasing the photon-number resolution in Stage B enables higher decision thresholds, thereby mitigating erroneous reversals induced by imperfect nulling. Moreover, the optimized threshold strategy ensures that the final error probability does not exceed the preliminary error probability by retaining the preliminary decision whenever Stage B provides insufficient evidence for its reversal. Numerical results show that the proposed receiver can retain a discrimination advantage over the conventional adaptive receiver operating under perfect interference.

These findings demonstrate the potential of combining adaptive non-Gaussian measurements with a co-propagating optical phase reference for robust coherent-state discrimination under common phase diffusion and imperfect interference. Future work will address differential phase fluctuations, optical losses, detector imperfections, and experimental implementation of the proposed architecture.

\begin{acknowledgments}
This work was supported by 
The Key Program of the Joint Funds of the National Natural Science Foundation of China (No.~U25D8016), 
The Innovative Talent Development Fund of Information Support Force Engineering University (No.~XJKT-QT-25-02-GW and No.~XJKT-QT-25-03-GW), 
and The Guangxi Science and Technology Program (No.~GuikeFN2600640539 and No.~FN2600640534).

\end{acknowledgments}

\section*{Author contributions}
E. B. conceived the study, performed the theoretical analysis and numerical simulations, and wrote the initial manuscript draft. J. P. and T. W. provided critical guidance on the research direction and methodology. C. D. and Z. Z. supervised the project, interpreted the results, and secured the funding. F. S., H. Y., Z. M., T. W., R. C., Y. R., Z. Z., and H. Z. offered expertise in specialized theoretical aspects and reviewed the manuscript.

\section*{Data Availability}
The data that support the findings of this study are available from the authors upon request.
\section*{Code Availability}
The custom scripts used to generate the results are available from the corresponding author on reasonable request.
\section*{Competing interests}
The Authors declare no Competing Financial or Non-Financial Interests.

\nocite{*}

\bibliography{my_citation}

@article{review_2021,
    author = {Burenkov, I. A. and Jabir, M. V. and Polyakov, S. V.},
    title = {Practical quantum-enhanced receivers for classical communication},
    journal = {AVS Quantum Sci.},
    volume = {3},
    number = {2},
    pages = {025301},
    year = {2021},
    month = {04},
    issn = {2639-0213},
    doi = {10.1116/5.0036959},
}

@book{Helstrom,
  author    = {Helstrom, Carl W.},
  title     = {Quantum Detection and Estimation Theory},
  publisher = {Academic Press},
  address   = {New York},
  year      = {1976},
  isbn      = {0123400503},
  series    = {Mathematics in Science and Engineering},
  volume    = {123}
}

@techreport{Kennedy,
  author      = {Kennedy, R. S.},
  title       = {A Near-Optimum Receiver for the Binary Coherent State Quantum Channel},
  institution = {Research Laboratory of Electronics, Massachusetts Institute of Technology},
  type        = {Quarterly Progress Report},
  number      = {108},
  pages       = {219--225},
  year        = {1973},
  month       = jan,
  address     = {Cambridge, MA}
}

@techreport{Dolinar,
  author      = {Dolinar, S. J.},
  title       = {An Optimum Receiver for the Binary Coherent State Quantum Channel},
  institution = {Research Laboratory of Electronics, Massachusetts Institute of Technology},
  type        = {Quarterly Progress Report},
  number      = {111},
  pages       = {115--120},
  year        = {1973},
  month       = oct
}

@article{ODR_02,
  author  = {Wittmann, Christoffer and Takeoka, Masahiro and Cassemiro, Kati{\'a} N. and Sasaki, Masahide and Leuchs, Gerd and Andersen, Ulrik L.},
  title   = {Demonstration of Near-Optimal Discrimination of Optical Coherent States},
  journal = {Phys. Rev. Lett.},
  volume  = {101},
  number  = {21},
  pages   = {210501},
  year    = {2008},
  month   = nov,
  doi     = {10.1103/PhysRevLett.101.210501},
}

@article{ODR_01,
  author  = {Takeoka, Masahiro and Sasaki, Masahide},
  title   = {Discrimination of the Binary Coherent Signal: {Gaussian}-Operation Limit and Simple Non-{Gaussian} Near-Optimal Receivers},
  journal = {Phys. Rev. A},
  volume  = {78},
  number  = {2},
  pages   = {022320},
  year    = {2008},
  month   = aug,
  doi     = {10.1103/PhysRevA.78.022320}
}

@article{Partition_MAP_ODR,
  title = {Practical Receiver for Optimal Discrimination of Binary Coherent Signals},
  author = {Sych, Denis and Leuchs, Gerd},
  journal = {Phys. Rev. Lett.},
  volume = {117},
  issue = {20},
  pages = {200501},
  numpages = {5},
  year = {2016},
  month = {Nov},
  publisher = {American Physical Society},
  doi = {10.1103/PhysRevLett.117.200501},
}

@article{TLO_BPSK_2002,
  title     = {Phase measurements with weak reference pulses},
  author    = {van Enk, S. J.},
  journal   = {Phys. Rev. A},
  volume    = {66},
  pages     = {042308},
  year      = {2002},
  doi       = {10.1103/PhysRevA.66.042308},
}

@article{Phase_Diffusion_01,
  title = {Optical Phase Estimation in the Presence of Phase Diffusion},
  author = {Genoni, Marco G. and Olivares, Stefano and Paris, Matteo G. A.},
  journal = {Phys. Rev. Lett.},
  volume = {106},
  number = {15},
  pages = {153603},
  year = {2011},
  doi = {10.1103/PhysRevLett.106.153603},
  publisher = {American Physical Society}
}

@article{Phase_Diffusion_02,
  title = {Squeezing Phase Diffusion},
  author = {Cialdi, Simone and Suerra, Edoardo and Olivares, Stefano and Capra, Stefano and Paris, Matteo G. A.},
  journal = {Phys. Rev. Lett.},
  volume = {124},
  number = {16},
  pages = {163601},
  year = {2020},
  doi = {10.1103/PhysRevLett.124.163601},
  publisher = {American Physical Society}
}

@article{Phase_Diffusion_03,
  author = {{Olivares}, Stefano and {Cialdi}, Simone and {Castelli}, Fabrizio and {Paris}, Matteo G.~A.},
  title = "{Homodyne detection as a near-optimum receiver for phase-shift-keyed binary communication in the presence of phase diffusion}",
  journal = {Phys. Rev. A},
  year = {2013},
  volume = {87},
  number = {5},
  eid = {050303},
  pages = {050303},
  doi = {10.1103/PhysRevA.87.050303},
}

@article{Qi_Bing_2015,
  title = {Generating the Local Oscillator ``Locally'' in Continuous-Variable Quantum Key Distribution Based on Coherent Detection},
  author = {Qi, Bing and Lougovski, Pavel and Pooser, Raphael C. and Grice, Warren and Bobrek, Miljko},
  journal = {Phys. Rev. X},
  volume = {5},
  number = {4},
  pages = {041009},
  year = {2015},
  doi = {10.1103/PhysRevX.5.041009}
}

@article{Tang_ming_2025,
    author = {Xitao Ji and Wenjie He and Junda Chen and Mingming Zhang and Yuqi Li and Ziwen Zhou and Zhuoxuan Song and Hao Wu and Siqi Yan and Kejin Wei and Zhenrong Zhang and Shuang Wang and Ming Tang},
    title = {{Quantum-secured DSP-lite data transmission architecture for AI-driven data centers}},
    volume = {7},
    journal = {Adv. Photonics},
    number = {6},
    publisher = {SPIE},
    pages = {066006},
    year = {2025},
    doi = {10.1117/1.AP.7.6.066006},
    URL = {https://doi.org/10.1117/1.AP.7.6.066006}
}

@article{Olivares_2024,
  title = {A robust hybrid receiver for binary phase-shift keying discrimination in the presence of phase noise},
  author = {Notarnicola, Michele N. and Olivares, Stefano},
  journal = {Int. J. Quantum Inf.},
  volume = {22},
  number = {6},
  pages = {2450008},
  year = {2024},
  doi = {10.1142/S0219749924500084},
}

@article{Enhao_Bai_ISKennedy,
  title   = {Near-optimal discrimination of displaced squeezed binary signals using displacement, inverse-squeezing, and photon-number-resolving detection},
  author  = {Bai, Enhao and Peng, Jian and Wu, Tianyi and Wen, Kai and Sun, Fengkai and Zhou, Chen and Li, Yong and Dong, Chen},
  journal = {npj Quantum Inf.},
  volume  = {12},
  number  = {1},
  pages   = {126},
  year    = {2026},
  doi     = {10.1038/s41534-026-01256-5}
}

@article{Helstrom_02,
  title   = {Discrimination of quantum states},
  author  = {Bergou, J{\'a}nos A.},
  journal = {J. Mod. Opt.},
  volume  = {57},
  number  = {3},
  pages   = {160--180},
  year    = {2010},
  doi     = {10.1080/09500340903477762}
}

@book{Helstrom_03,
  title     = {Quantum Communications},
  author    = {Cariolaro, Gianfranco},
  publisher = {Springer},
  address   = {Cham},
  year      = {2015},
  doi       = {10.1007/978-3-319-15600-2},
  isbn      = {978-3-319-15599-9}
}

@ARTICLE{imperfect_xi_01,
  author={Li, Ke and Zuo, Yuan and Zhu, Bing},
  journal={IEEE Photonics Technol. Lett.},
  title={Suppressing the Errors Due to Mode Mismatch for  $M$-Ary PSK Quantum Receivers Using Photon-Number-Resolving Detector},
  year={2013},
  volume={25},
  number={22},
  pages={2182-2184},
  doi={10.1109/LPT.2013.2282155}
}

@article{imperfect_xi_02,
  title = {Robust Measurement for the Discrimination of Binary Coherent States},
  author = {DiMario, M. T. and Becerra, F. E.},
  journal = {Phys. Rev. Lett.},
  volume = {121},
  issue = {2},
  pages = {023603},
  numpages = {6},
  year = {2018},
  month = {Jul},
  doi = {10.1103/PhysRevLett.121.023603},
}

@article{SHD_review_xi,
  title   = {Self-Homodyne Detection in Optical Communication Systems},
  author  = {Puttnam, Benjamin J. and Lu{\'i}s, Ruben S. and Delgado Mendinueta, Jos{\'e} Manuel and Sakaguchi, Jun and Klaus, Werner and Kamio, Yukiyoshi and Nakamura, Moriya and Wada, Naoya and Awaji, Yoshinari and Kanno, Atsushi and Kawanishi, Tetsuya and Miyazaki, Tetsuya},
  journal = {Photonics},
  volume  = {1},
  number  = {2},
  pages   = {110--130},
  year    = {2014},
  doi     = {10.3390/photonics1020110}
}

@article{SHD_xi,
  title   = {Demonstration of Turbulence-Resilient Self-Homodyne 12-Gbit/s 16-QAM Free-Space Optical Communications Using a Transmitted Pilot Tone},
  author  = {Zhou, Huibin and Zhang, Runzhou and Su, Xinzhou and Duan, Yuxiang and Song, Haoqian and Song, Hao and Zou, Kaiheng and Boyd, Robert W. and Tur, Moshe and Willner, Alan E.},
  journal = {J. Lightwave Technol.},
  volume  = {41},
  number  = {11},
  pages   = {3438--3445},
  year    = {2023},
  doi     = {10.1109/JLT.2023.3254003}
}
\end{document}